# *In situ* extreme-ultraviolet pulse characterization via momentum-resolved Volkov sidebands

**Takuya Okamoto[1,*], Ryo Yoshioka[1,2], Kohei Nagai[1], Yasushi Shinohara[1,3], Yoji Kunihashi[1], Ikufumi Katayama[2], Jun Takeda[4], Haruki Sanada[1], and Katsuya Oguri[1]**

[1] *Basic Research Laboratories, NTT, Inc., 3-1 Morinosato-Wakamiya, Atsugi, Kanagawa 243-0198, Japan*

[2] *Department of Physics, Yokohama National University, 79-5 Tokiwadai, Hodogaya-ku, Yokohama, Kanagawa 240-8501, Japan*

[3] *NTT Research Center for Theoretical Quantum Information, NTT, Inc., 3-1 Morinosato-Wakamiya, Atsugi, Kanagawa 243-0198, Japan*

[4] *SIT Research Laboratories, Shibaura Institute of Technology, 3-7-5 Toyosu, Koto-ku, Tokyo 135-8548, Japan*

* tky.okamoto@ntt.com

## Abstract

**We demonstrate *in situ* characterization of extreme-ultraviolet (EUV) probe pulses in time- and angle-resolved photoemission spectroscopy (tr-ARPES). By exploiting the momentum selectivity of ARPES, we isolate Volkov-sideband signals in momentum space to avoid responses of intrinsic carrier dynamics in samples. We then reconstruct the temporal intensity and spectral phase of the 42-eV EUV pulses by applying photoelectron cross-correlation frequency-resolved optical gating (eXFROG) to these signals. The retrieved EUV pulses exhibit a duration of 5.5 fs and a group delay dispersion of 4.8 $fs^2$. For eXFROG, we employed 7.4-fs post-compressed near-infrared pump pulses as a temporal gate, which also enables sub-10-fs optical excitation. Our work thus provides a practical route toward few-femtosecond tr-ARPES with increasingly stringent temporal resolution requirements.**

Time- and angle-resolved photoemission spectroscopy (tr-ARPES) provides direct access to the nonequilibrium electronic dynamics of solids with simultaneous energy, momentum, and temporal resolution. Recent advances in femtosecond light sources and photoelectron detection techniques have enabled the investigation of a broad range of ultrafast phenomena[1,2], including light-induced electronic modifications[3], Floquet states[4,5], and exciton dynamics[6,7]. Subcycle-resolved ARPES has further revealed coherent electron motion driven by terahertz and mid-infrared fields[8,9], while ultrafast measurements with near-10-fs temporal resolution have resolved the earliest stages of electron–electron scattering[10]. These advances motivate the development of tr-ARPES with much higher temporal resolution reaching the few-femtosecond regime.

Accessing the few-femtosecond regime requires not only the generation of sub-10-fs pump and probe pulses but also precise temporal characterization of these pulses. Characterizing extreme-ultraviolet (EUV) pulses is particularly challenging because conventional nonlinear-optical diagnostics are not readily applicable at these photon energies. The temporal resolution of tr-ARPES is commonly estimated from transients of photoexcited carrier populations[6,10,11]. However, these transients inevitably contain contributions from both the temporal properties of laser pulses and the intrinsic carrier dynamics of samples. Furthermore, spectral phase becomes increasingly critical in the few-femtosecond regime, where even slight chirp significantly broadens the temporal profile of EUV pulses and degrades temporal resolution. Accurate characterization of the EUV spectral phase is therefore essential for evaluating the temporal resolution of tr-ARPES.

Photoelectron-based diagnostics developed in attosecond science provide an alternative route to EUV pulse characterization by encoding temporal and spectral information of EUV pulses into photoelectrons. These methods include frequency-resolved optical gating approaches[12,13,14], attosecond streaking[15], and reconstruction of attosecond beating by interference of two-photon transitions[16]. In laser-assisted photoemission, photoelectrons emitted in the presence of a synchronized near-infrared (NIR) field exchange photons with the dressing field, giving rise to Volkov sidebands[17]. These sidebands have previously been exploited as cross-correlation signals between NIR and EUV pulses[3,7]. Importantly, the momentum-space selectivity of ARPES provides an additional degree of freedom: momentum regions dominated by Volkov-sideband contributions can be isolated from intrinsic excitation dynamics of samples. This capability suggests using the tr-ARPES measurement itself as an *in situ* EUV pulse diagnostic at the sample position.

Here, we demonstrate this approach by combining few-cycle post-compressed NIR pump pulses with *in situ* characterization of the EUV probe pulses in a tr-ARPES system. The NIR pump pulses are compressed down to 7.4 fs using a multiple-plate continuum (MPC) compressor[18,19]. Using photoelectron cross-correlation frequency-resolved optical gating (eXFROG) applied to momentum-resolved Volkov sideband signals, we retrieve the temporal intensity and the spectral phase of the 42-eV EUV probe pulses. Our work lays the metrological foundation for few-femtosecond tr-ARPES with accurately characterized temporal resolution.

Figure 1 illustrates the schematic of the experimental setup. The fundamental NIR pulses were generated by a 3-kHz Ti:sapphire multipass chirped-pulse amplifier (FEMTOPOWER HE CEP4, Spectra-Physics Vienna), which delivered 2-mJ pulses centered at 787 nm with a pulse duration of 25 fs. The output beam was divided by a beam splitter, directing 20% of the pulse energy to the pump arm and the remaining 80% to high-harmonic generation (HHG) for the EUV probe pulses. A key feature of this setup is the independent pulse compression only in the pump arm using a compact MPC compressor. Compared with conventional techniques[11,20,21], MPC compression offers the advantages of both a much shorter optical path and substantially lower pulse-energy requirements for few-cycle compression. Consequently, it enables a compact and mechanically stable pump–probe delay line preserving femtosecond temporal resolution while making more efficient use of the available pulse energy.

The NIR pump pulses were post-compressed down to sub-10-fs duration. The MPC compressor comprised four 0.1-mm-, two 0.2-mm-, and two 0.5-mm-thick sapphire plates arranged at Brewster's angle. Prior to the MPC stage, the beam was spatially filtered with an iris and focused to a peak intensity of ~3.6 $TW/cm^2$, below the air-breakdown threshold[22]. The first sapphire plate was positioned approximately one Rayleigh length beyond the focal point on the diverging side, while the remaining plates were arranged with a uniform spacing of 7.6 mm. The spectral broadening is presented in Fig. 2(a). Up to the third plate, the spectrum broadened symmetrically owing to self-phase modulation. Beginning with the fourth plate, the spectrum developed an asymmetric blue tail, possibly owing to self-steepening. The resulting spectrum had a slightly blue-shifted central wavelength of 773 nm and supported a Fourier-transform-limited pulse duration of 5.2 fs. Owing to conical emission, the outer-ring components were spatially filtered with an iris, as depicted in the insets of Fig. 2(a). These spectrally broadened pulses were compensated with chirped pair mirrors providing a total group delay dispersion (GDD) of $-500$ $fs^2$. The duration of the compressed pulses was measured by interferometric autocorrelation based on second-harmonic generation (SHG) (FemtoMeter, Spectra-Physics Vienna), as shown in Fig. 2(b). The autocorrelation trace exhibited a full width at half maximum (FWHM) of 14 fs, corresponding to a pulse duration of 7.4 fs under the assumption of a $sech^2$ intensity profile. In this experiment, spectral broadening was intentionally limited to avoid spectral overlap between the fundamental and SHG signals in the autocorrelation measurements. Additional sapphire plates or further optimization of their positions could enable shorter pump pulses and further improve the temporal resolution of tr-ARPES.

To verify the suitability for tr-ARPES, we checked the beam quality and power stability of the 7.4-fs NIR pump pulses. Spatial–spectral homogeneity was evaluated by scanning a 150-μm-diameter pinhole across the horizontal beam profile, as shown in Fig. 2(c). The homogeneity was calculated following Ref. [23], as plotted in Fig. 2(d), yielding an effective homogeneity of 96.2% within the $1/e^2$ beam diameter. The beam quality was also characterized using $M^2$ values according to the D4σ definition in ISO 11146, yielding $M_x^2$ (horizontal) and $M_y^2$ (vertical) values of 1.52 and 1.20, respectively (Fig. 2(e)). Long-term stability was assessed by continuously monitoring the average output power over 7 hours. As shown in Fig. 2(f), the output remained highly stable at 51.5 ± 0.6 mW. A weak periodic modulation with a period of ~1 hour was attributed to residual laboratory temperature fluctuations associated with the air-conditioning control cycle. These results demonstrate that the MPC enables the generation of sub-10-fs NIR pump pulses with high beam quality and long-term stability, both of which are essential for reliable tr-ARPES measurements.

The EUV probe pulses were generated via HHG driven by the uncompressed NIR pulses in the probe arm. The pulses were focused into Ar gas enclosed in a metal gas cell with a 3-mm-diameter hole at a peak intensity of $2.0 \times 10^{14}$ W/cm$^2$. The 27th harmonic (42 eV) with an FWHM bandwidth of 0.46 eV was selected using two SiC/Mg multilayer mirrors, which avoid the pulse-front tilt and temporal broadening associated with diffraction-grating monochromators[24]. The second SiC/Mg multilayer mirror was concave to image the HHG source onto the sample surface. Residual NIR driving pulses were blocked by a 300-nm-thick Al filter mounted on a holed fused-silica window to maintain ultrahigh vacuum ($\sim 10^{-7}$ Pa) in the measurement chamber. Photoelectrons were detected using a hemispherical electron analyzer (R3000, Scienta Omicron). The overall energy resolution of the tr-ARPES with HHG pulses was $0.53 \pm 0.02$ eV, determined from a fit to the Fermi edge of Au.

Pump–probe measurements were performed using the 7.4-fs NIR pump pulses and the 42-eV EUV probe pulses. A cleaved bulk 2H-$WSe_2$ crystal (HQ Graphene, Netherlands) was employed as a testbed because of its well-established electronic structure[25]. The polarization of NIR pump pulses was controlled with a half-wave plate, while their dispersion was finely adjusted using fused-silica plates. The NIR pump pulses were transmitted through the holed fused-silica window and focused onto the sample in a non-collinear geometry. The pulse energy was adjusted to 13 μJ using a neutral-density filter, corresponding to a peak intensity of $2.4 \times 10^{12}$ W/cm$^2$ on the $WSe_2$.

Figure 3(a) shows representative tr-ARPES spectra measured along the Γ–K direction at several pump–probe delays $\tau$ under *p*-polarized NIR pump pulses. Near $\tau = 0$ fs, a replica band appears approximately one pump-photon energy (~1.5 eV) above the valence band while preserving its dispersion [Fig. 3(b)]. We attribute this replica to the Volkov sideband generated by the interaction between the emitted photoelectrons and the NIR field $\mathcal{E}_{\mathrm{NIR}}(t)$[17], as further supported by its disappearance under *s*-polarized NIR pulses [Fig. 3(c)]. Because the Volkov sideband arises from laser-assisted transitions of photoelectrons into the continuum, its dependence on $\tau$ provides a suitable basis for characterizing the temporal overlap of $\mathcal{E}_{\mathrm{NIR}}(t)$ and the EUV field $\mathcal{E}_{\mathrm{EUV}}(t)$. The momentum selectivity of ARPES allows the Volkov-sideband signals to be isolated from intrinsic carrier dynamics, such as those around the K and Σ points, enabling *in situ* EUV pulse characterization.

The EUV pulses were characterized with momentum-resolved eXFROG. By exploiting energy-resolved photoelectron spectrograms of the Volkov-sideband signal, we reconstruct both the temporal intensity profile and the spectral phase of the EUV pulses. In momentum regions without resonant states of $WSe_2$, the photoelectron spectrogram $I(E, \boldsymbol{p}, \tau)$, measured as a function of the photoelectron kinetic energy $E$ and photoelectron momentum $\boldsymbol{p}$, can be described using Volkov states. Under the weak dressing-field approximation, the photoelectron spectrogram reduces to the standard XFROG trace $S_{\mathrm{XFROG}}(E, \tau) = \left| \int \mathrm{d}\, t \, \mathcal{E}_{\mathrm{EUV}}(t) \, \mathcal{E}_{\mathrm{NIR}}(t - \tau) \exp(iEt/\hbar) \right|^2$ [17]. Compared with gaseous media, solids have a broader distribution of initial-state energies $E_i$. The measured spectrogram is therefore expressed as a convolution of XFROG traces with the initial-state energy distribution $\rho_n$ as

$$I(E, \mathbf{p}, \tau) = \sum_n \int \mathrm{d}\, E_i \, \rho_n(\boldsymbol{k}_{\parallel}, E_i) S_{\mathrm{XFROG}}(E - E_i, \tau) \tag{1}$$

where $\boldsymbol{k}_{\parallel}$ is the in-plane crystal momentum and $n$ is the band index. When the photoemission signal is selected from a momentum region where only a single initial-state band $n$ contributes, the summation over $n$ in Eq. (1) reduces to a single term. This single-band expression enables the use of a standard XFROG retrieval algorithm to be applied after deconvolution with $\rho_n$.

We retrieved the EUV pulse properties using the least-squares generalized projections algorithm (LSGPA)[26]. The eXFROG trace was constructed from the momentum-resolved Volkov sideband signals at $k_{\parallel} = 0.3 \, \text{Å}^{-1}$ by integrating over a 30-pixel momentum window (0.09 $\text{Å}^{-1}$ width), as shown in Fig. 4(a). In this momentum region, the nearly degenerate valence bands can be treated as a single effective band, allowing us to use the single-band form of Eq. (1). For the retrieval, the eXFROG spectrogram was preprocessed by high-frequency noise filtering (< 6 fs and < 0.2 eV) and intensity thresholding (< 20%) with a smoothed threshold edge. This preprocessed eXFROG spectrogram was deconvolved using the initial-state energy distribution $\rho_n$, independently measured with a He lamp (Lorentzian, FWHM: 0.52 eV), via Wiener deconvolution. The resulting deconvolved and retrieved eXFROG traces are shown in Figs. 4(b) and 4(c), respectively. For the retrieval, the NIR gate was simply modeled as a pulse with a $\mathrm{sech}^2$ temporal profile, a duration of 7.4 fs (FWHM), and a flat spectral phase. The normalized root-mean-square error in this retrieval was 5.6%.

The eXFROG retrieval provides the EUV pulse profiles in both the temporal and spectral domains. The retrieved temporal intensity profile exhibits a slight asymmetry, as shown in Fig. 4(d). For comparison, a previous study reported an 8-fs pulse duration for the 27th harmonic selected using a SiC/Mg multilayer monochromator, based on intensity autocorrelation assuming a Gaussian temporal profile [27]. In contrast, eXFROG retrieval has the advantage of both the temporal intensity profile and spectral phase without assumption. Figure 4(e) shows the retrieved EUV spectrum with phase information. Since eXFROG retrieval relies on photoelectron kinetic energies and the spectral shape of $\rho_n$, the retrieved EUV spectrum contains an arbitrary energy offset. The retrieved spectrum has an FWHM bandwidth of 0.46 eV and agrees well with the spectrum independently measured using an EUV spectrometer. The latter is shown in Fig. 4(e) as the shaded area, with its energy axis shifted by −42.1 eV. The retrieved spectral phase [Fig. 4(e)] was fitted with a quadratic function, yielding a GDD of 4.8 $fs^2$. Although previous reports have shown negative harmonic chirps arising from the atomic dipole phase[28], our data exhibited a positive GDD. This sign is not universal and be modified by the spectral phase of the driving pulses[28,29] and plasma-induced phase modulation during the HHG process[30]. The origin of the positive GDD cannot be uniquely identified from the present data. Nevertheless, the agreement between the retrieved and independently measured spectra supports the consistency of the reconstruction, thereby demonstrating the feasibility of *in situ* EUV-pulse diagnostics using momentum-resolved eXFROG in tr-ARPES.

The momentum-resolved eXFROG technique is potentially applicable to a variety of materials. Reliable reconstruction requires isolating Volkov-sideband signals from intrinsic carrier dynamics of samples in energy and momentum, as well as a well-characterized initial-state energy distribution. Although it is not restricted to a single initial-state band, overlapping bands may introduce uncertainties in the retrieval. Therefore, selecting a momentum region that permits an effective single-band description, as demonstrated in this study, is advantageous for reliable EUV pulse diagnostics.

In summary, we demonstrated *in situ* characterization of EUV probe pulses in the tr-ARPES system using the momentum-resolved eXFROG with post-compressed 7.4-fs NIR pulses. By selecting photoemission signals in momentum space, we isolated the Volkov-sideband signals from contributions arising from intrinsic carrier dynamics and retrieved a pulse duration of 5.5 fs and a GDD of 4.8 $fs^2$ for the 42-eV EUV pulses. This approach enables EUV-pulse diagnostics directly at the sample position while preserving the capability to investigate ultrafast carrier dynamics, providing a route toward quantitatively characterized few-femtosecond tr-ARPES.

## Supplementary Material

Supplementary movies are not included in this preprint and are intended to accompany the journal version.

## Acknowledgements

The authors thank Hiroki Mashiko (NTT Advanced Technology Corporation) for valuable discussions.

## Conflict of Interest

The authors have no conflicts to disclose.

## Data availability

The data that support the findings of this study are available from the corresponding author upon reasonable request.

## Author Contributions

**Takuya Okamoto:** Conceptualization (lead); Methodology (equal); Investigation (equal); Data curation (equal); Formal analysis (lead); Software (lead); Validation (equal); Visualization (lead); Writing – original draft. **Ryo Yoshioka:** Conceptualization (supporting); Methodology (equal); Investigation (equal); Data curation (equal); Formal analysis (supporting); Validation (equal); Writing – review & editing. **Kohei Nagai:** Methodology (supporting); Data curation (supporting); Formal analysis (supporting); Validation (equal)；Writing – review & editing. **Yasushi Shinohara:** Software (supporting); Writing – review & editing. **Yoji Kunihashi:** Writing – review & editing. **Ikufumi Katayama:** Project administration; Writing – review & editing. **Jun Takeda:** Project administration; Writing – review & editing. **Haruki Sanada:** Funding acquisition; Project administration; Writing – review & editing. **Katsuya Oguri:** Conceptualization (supporting); Methodology (supporting); Resources; Funding acquisition; Project administration; Supervision; Writing – review & editing.

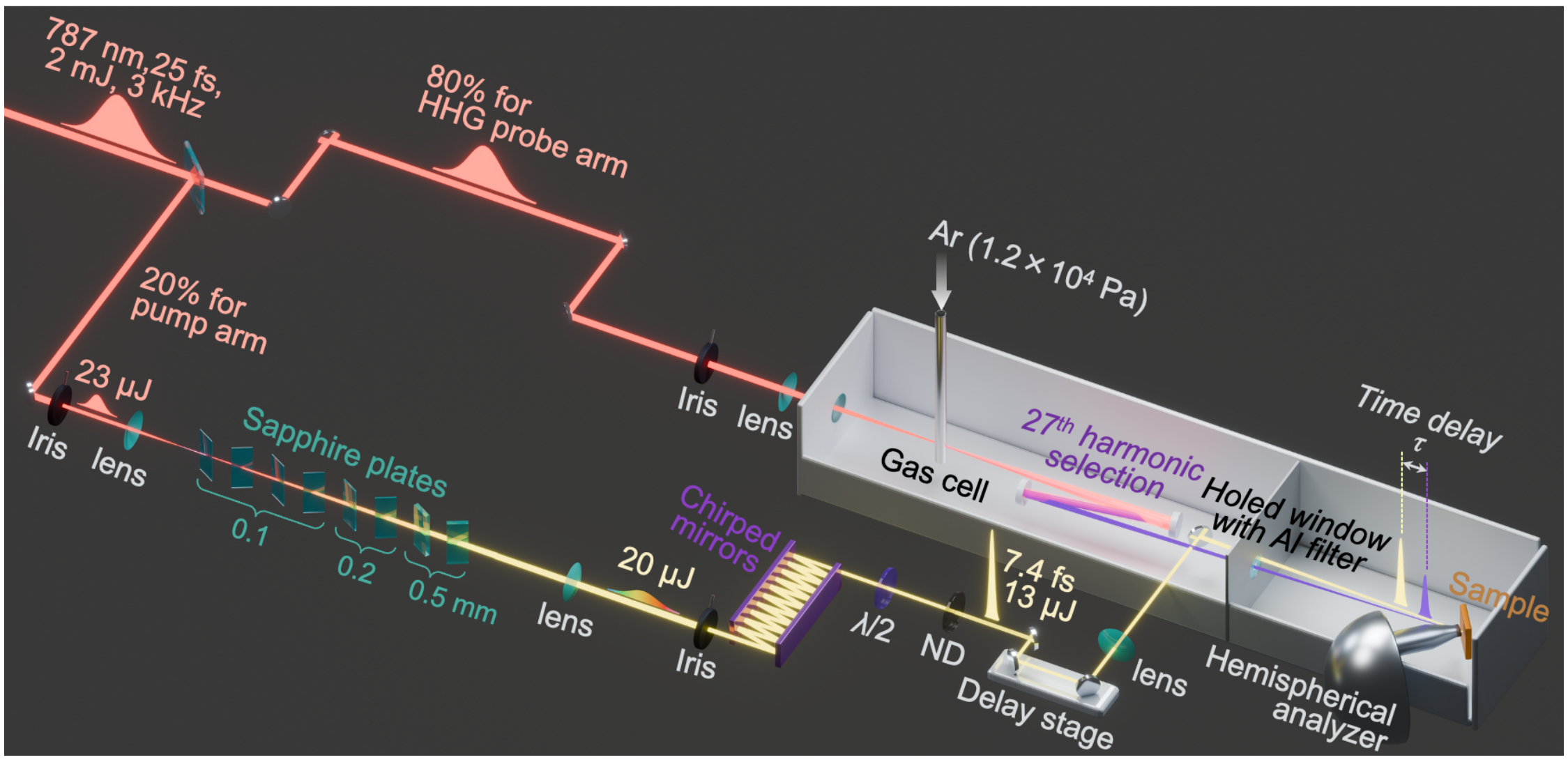

**FIG. 1.** Schematic illustration of the tr-ARPES setup. ND: neutral-density filter; $\lambda/2$: half-wave plate.

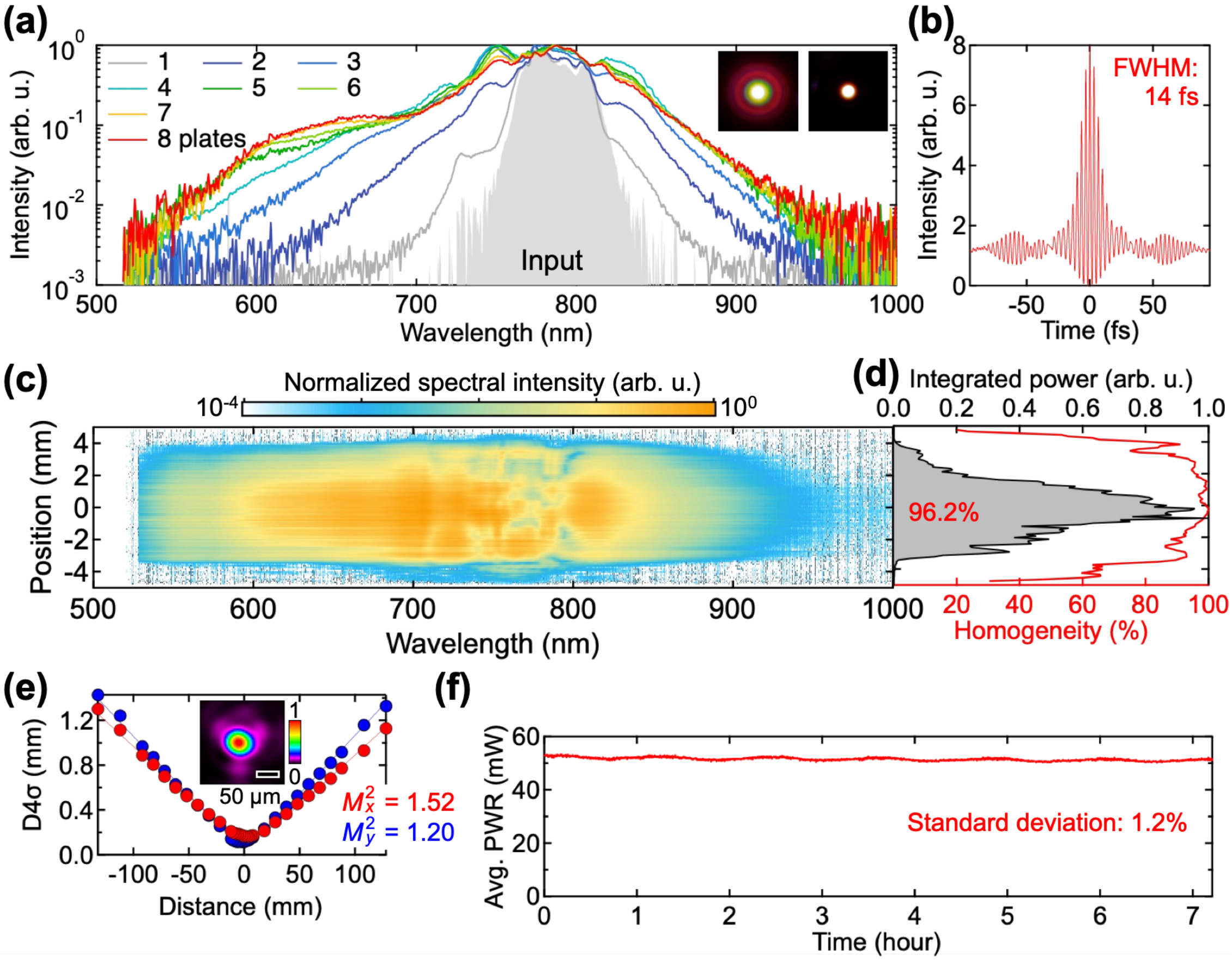

**FIG. 2.** Characterization of the post-compressed NIR pump pulses. (a) Spectral broadening obtained with different numbers of sapphire plates in the MPC stage. Insets show photographs of the beam profile before (left) and after (right) spatial filtering. (b) SHG interferometric autocorrelation trace. (c) Spatial–spectral intensity distribution measured along the horizontal beam profile. (d) Spectrally integrated beam profile and corresponding spatial–spectral homogeneity. The effective homogeneity within the $1/e^2$ beam diameter is 96.2%. (e) $M^2$ measurement. The inset shows the beam profile at the focus. (f) Average power stability measured over 7 h.

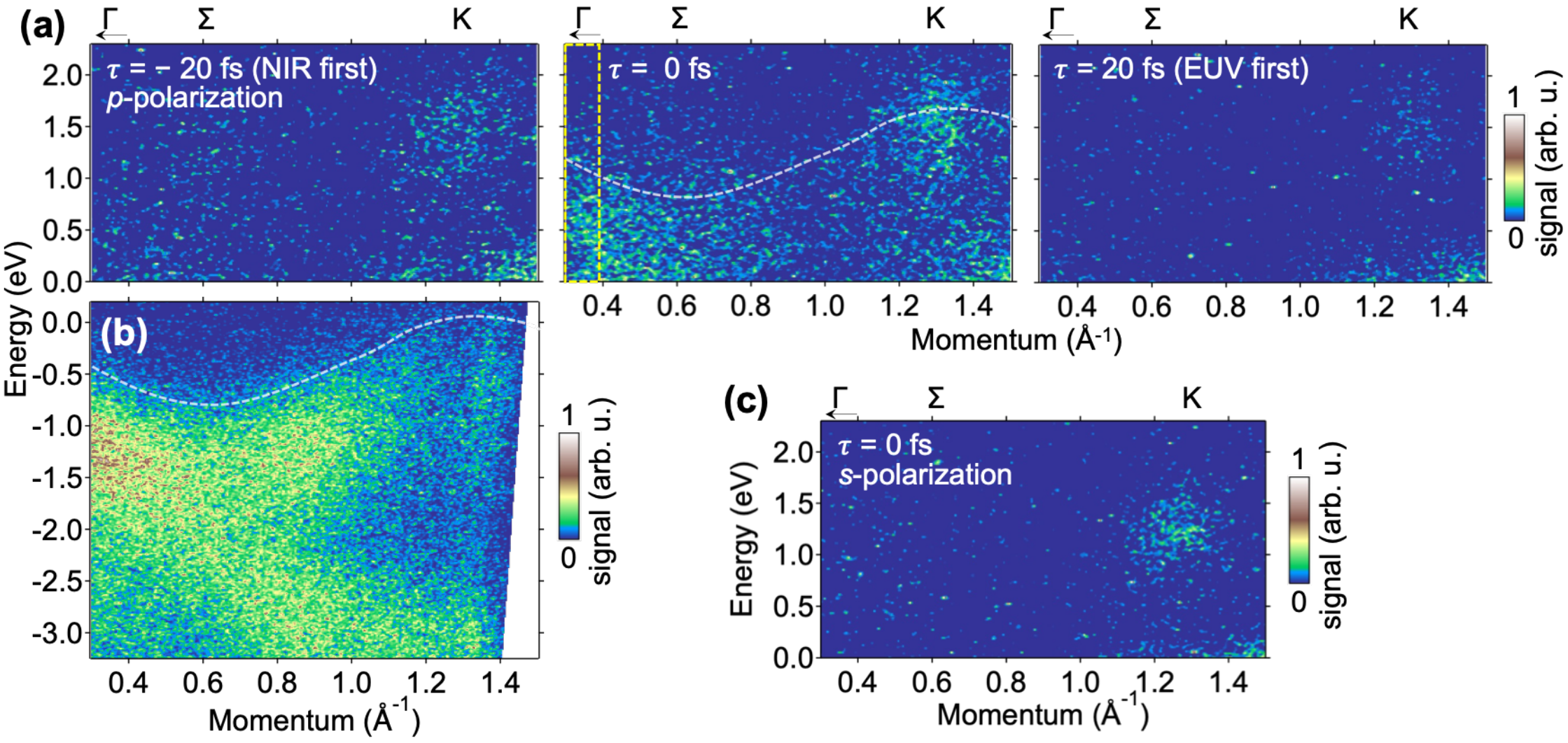

**FIG. 3.** tr-ARPES spectra of bulk $2H\text{-}WSe_2$. (a) Representative tr-ARPES spectra measured along the Γ–K direction at selected pump–probe delays $\tau$ using *p*-polarized NIR pump pulses. The white dashed curve serves as a guide to the eye for the Volkov sideband. The yellow dashed box indicates the energy–momentum region used to construct the eXFROG trace in Fig. 4(a). (b) Valence-band map measured without the NIR-pump excitation. The white dashed curve serves as a guide to the eye for the valence-band dispersion, which is replicated as a Volkov sideband at $\tau = 0$ fs in (a). (c) tr-ARPES spectrum measured with *s*-polarized NIR pump pulses at $\tau = 0$ fs, showing the absence of the Volkov sideband.

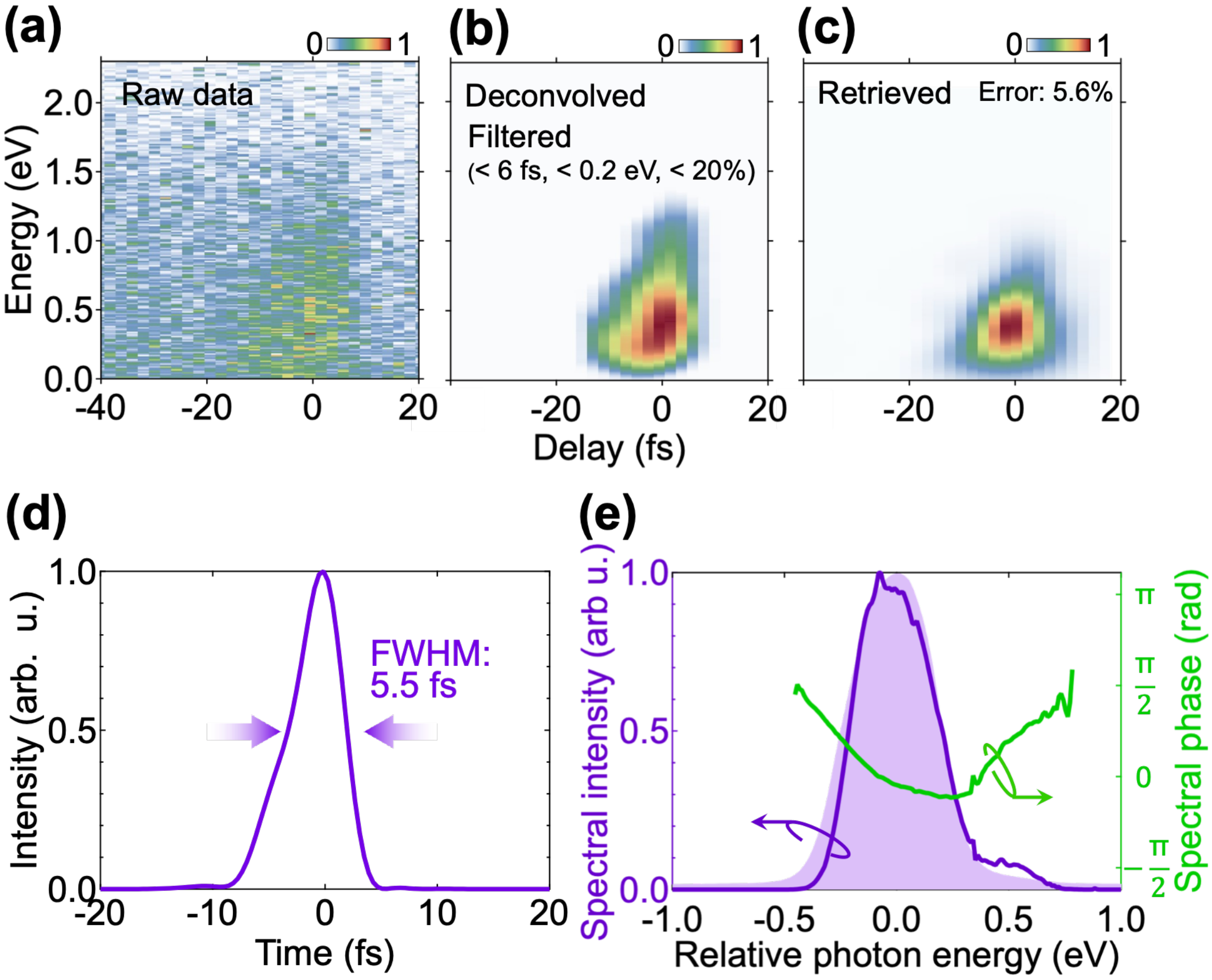

**FIG. 4.** *In situ* temporal characterization of the EUV probe pulses using momentum-resolved eXFROG. (a) Experimental eXFROG trace obtained from the Volkov-sideband signals at $k = 0.3\ \text{Å}^{-1}$. (b) eXFROG trace after noise filtering, intensity thresholding, and Wiener deconvolution. (c) Reconstructed eXFROG trace. (d) Retrieved temporal intensity profile of the EUV pulses. (e) Retrieved spectral intensity (purple solid curve) and spectral phase (green curve). The shaded area represents the EUV spectrum measured with a spectrometer.